\documentclass[conference]{IEEEtran}
\IEEEoverridecommandlockouts
\usepackage{cite}
\usepackage{amsmath,amssymb,amsfonts}
\usepackage{graphicx}
\usepackage{textcomp}
\usepackage{xcolor}
\usepackage{algorithm}
\usepackage{algpseudocode}
\usepackage{todonotes}
\usepackage{xurl}
\usepackage{hyperref}
\usepackage{comment}
\def\BibTeX{{\rm B\kern-.05em{\sc i\kern-.025em b}\kern-.08em
    T\kern-.1667em\lower.7ex\hbox{E}\kern-.125emX}}
\begin{document}

\title{Application of gate-based quantum computing for site energy dispatch optimization\\
}

\author{\IEEEauthorblockN{ Karen Wintersperger, Hila Safi}
\IEEEauthorblockA{\textit{Siemens Foundational Technologies} \\
Munich, Germany \\
\{karen.wintersperger, hila.safi\}@siemens.com}
\and
\IEEEauthorblockN{David Almagro Cabrera, Jeremy Wiles, Brian Schmidly}
\IEEEauthorblockA{\textit{Siemens Smart Infrastructure} \\
Alburquerque, USA \\
\{david.almagro-cabrera, jeremy-ralph.wiles, \\ brian.schmidly\}@siemens.com}}

\maketitle

\begin{abstract}
The growing penetration of distributed and renewable generation
increases the need for flexible and efficient microgrid operation.
Quantum optimization offers a potential approach for solving such problems,
but realistic scheduling formulations typically require more qubits than
are available on current hardware. This work investigates how a realistic
microgrid scheduling problem can be adapted and executed on current gate-based
quantum hardware using the Quantum Approximate Optimization Algorithm (QAOA) and a variant without parameter optimization, highlighting practical considerations.
To reduce the problem size, the scheduling horizon is represented through averaged
time-step data, enabling smaller instances that preserve the main characteristics
of the original problem. Particular attention is given to reducing the number of
quantum processing unit (QPU) evaluations while maintaining solution quality
under hardware noise. We introduce a hybrid classical optimizer combining
features of ADAM and SPSA for noisy variational optimization. In addition,
parameters obtained from a smaller averaged instance are used to initialize
larger problem instances, reducing the required optimization effort.
The resulting quantum solutions are evaluated on real quantum hardware from Rigetti and IQM and compared with noiseless simulation and a classical mixed-integer linear programming (MILP) benchmark. While the results from the quantum hardware are not yet sufficient, the developed parameter and optimizer settings will be useful for future applications of quantum computers. 
\end{abstract}



\section{Introduction}
Rapid growth of distributed and renewable generation is increasing operational
and planning stress on power networks, especially where transmission and
interconnection expansion lag resource deployment. These challenges are highly
local, depending on network topology, demand patterns, and renewable generation profiles. 
Economically scalable microgrid adoption requires standardized, repeatable design
and operational approaches. Advanced optimization---including quantum methods---could materially improve the economics and speed of deployment of behind the meter (BTM) microgrids, which are often easier to realize commercially than larger community microgrids. 
This work addresses the optimal energy dispatch in a single microgrid with priorities being to minimize the total cost while preserving power balance and islanding capability in case of outages. The underlying optimization is a mixed-integer nonlinear program (MINLP) combining binary switching decisions with continuous dispatch variables, making the problem inherently non-convex and NP-hard. 
Classical MILP solvers linearize quadratic cost functions through piecewise approximations, introducing modelling error. 
The underlying optimization problem maps naturally
to a Quadratic unconstrained binary optimization (QUBO) formulation, which is well-suited
for various quantum approaches, making this problem class a potential candidate for near-term quantum advantage.
Among available quantum-computing approaches, this work focuses on gate-based quantum
hardware and variational quantum algorithms. For present-day devices, performance
depends not only on noise robustness, but also on reducing the number of costly
quantum objective-function evaluations.

Microgrid energy management is commonly formulated using
mixed-integer optimization. Classical approaches include MILP-based
scheduling of grid-connected microgrids~\cite{luna_2017} and degradation-aware
battery dispatch~\cite{aziz_2025}. More detailed network and operational
constraints can lead to MINLP formulations that require linearization
to remain computationally tractable~\cite{silva_2021}, while increasing
model detail further raises optimization complexity~\cite{kotzur_2021}. Quantum
approaches have recently been explored as an alternative~\cite{Asueta_2025}, Alonso et al.~\cite{alonso_2025}
formulate energy-community scheduling as a QUBO and evaluate QAOA on
superconducting quantum hardware. This work extends that
direction to BTM microgrid dispatch with islanding constraints
and focuses on reducing quantum objective-function evaluations.

The main contributions of this paper are: (i) implementation of a realistic BTM microgrid
optimization problem on physical gate-based quantum hardware; (ii) a modified classical
optimizer designed to reduce function evaluations and overall runtime; (iii) an improved
initial-parameter strategy to accelerate convergence; and (iv) benchmarking of the quantum
results against a classical MILP-QUBO solver.
This paper is augmented by a \href{https://github.com/HilaSafi/iecon_2026.git}{reproduction package}~\cite{Mauerer:2022}.




\section{Problem Description and Model}
\subsection{Model for the site problem}
We consider a microgrid consisting of a battery, a load, and a photovoltaic unit (PV). The microgrid can be connected to the community grid to transfer energy either into the microgrid or to sell excess energy from the microgrid. The battery is described by a capacity $B_{max}$, an initial state of charge $SoC_0$ and fixed energy transfer steps $E^{ch}$ and $E^{dis}$ for charging and discharging it. The load $L(t)$ and the energy from PV production, $PV(t)$ at every time step $t$ are given as inputs. 

\subsubsection{Battery operation}
The battery operation is described by binary decision variables $x_t^{ch}, x_t^{dis} \in [0,1]$ where a value of 1 means that the battery is charging or discharging at time $t$, respectively. The energy transfers at time $t$ are described as $b_t^{ch} = E^{ch} x_t^{ch}$ and $b_t^{dis} = E^{dis} x_t^{dis}$.
The battery cannot charge and discharge at the same time:
\begin{align}
    x_t^{ch} + x_t^{dis} \leq 1. \label{eq:charge_const}
\end{align}
To ensure operation when there is no energy available from the PV or the grid, we require that the battery’s state of charge always exceeds a minimum level $B_{min}$. Depending on the current load this corresponds to a certain operation time, which is called \emph{contracted resiliency time}. Thus, at every time step, the state of charge $SoC(t)$ of the battery needs to lie within the following bounds:
\begin{align}
    B_{min} \leq SoC(t) \leq B_{max}, \label{eq:soc_const}
\end{align}
where the state of charge is defined as $SoC(t) = SoC_0 + \sum_{\tau=1}^{t-1} (b_{\tau}^{ch}-b_{\tau}^{dis})$.
If, in case of an outage, the battery's state of charge is greater than $B_{min}$, additional operation time can be provided. For this \emph{uncontracted resiliency time} an extra payment is rewarded. 
At each time step $t$, the total resiliency time if there would be an outage at that moment in time and all of the available energy would be used is given by $\frac{SoC(t)+PV(t)}{L(t)}$. 
The additional reward per h for uncontracted resiliency, $r_{\text{res}}(t)$, is only paid for the resiliency time provided on top of the contracted resiliency time, $t_{\text{con}}$. To obtain the effective uncontracted resiliency reward, we multiply the reward per h by the probability that an outage occurs during one hour, $p_{\text{out}}(t)$. This probability could be time-dependent to account for previously known variations, i.e., the Hurricane season, but for simplicity, we chose it to be constant.   
The total cost term which is added to the cost function is then given by
\begin{align}
c_{\text{res}} =  r_{\text{res}} p_{\text{out}} \sum_{t=1}^T \left(\frac{SoC(t)+PV(t)}{L(t)+\varepsilon} - t_{\text{con}} \right), \label{eq:res}
\end{align}
where $\varepsilon$ denotes a small number to avoid dividing by $0$ in case that $L(t) = 0$.

\subsubsection{Energy exchange with the grid}

To bound the number of binary variables, the energy exchange with the grid is restricted to a fixed transfer step $E^{gr}$, which is the same for buying energy from and selling energy to the grid. The amounts of energy transferred at time $t$ are denoted by $g_t^{in}$ and $g_t^{out}$ and are derived from binary variables $y_{t}^{in}$, $y_{t}^{out} \in [0,1]$ as $g_t^{in} = E^{gr} y_{t}^{in}$ and $g_t^{out} = E^{gr} y_{t}^{out}$. Here, a value of $1$ indicates whether energy is bought from or sold to the grid at time $t$. We require that energy cannot be bought and sold at the same time:
\begin{align}
    y_t^{in} + y_t^{out} \leq 1. \label{eq:grid_const}
\end{align}

\subsection{QUBO model}
We model the energy optimization as a QUBO problem containing only a single total cost function that can be used with the QAOA algorithm. The constraints are therefore modelled as cost terms multiplied by Lagrange multipliers $\lambda$ to increase their weight compared with the optimization term. The exclusivity constraints for battery operation and grid exchange in \ref{eq:charge_const} and \ref{eq:grid_const} are written as 
\begin{align}
    H_{ch} = \lambda_{ch} \sum_{t=1}^T x_t^{ch} x_t^{dis}, \quad H_{gr} = \lambda_{gr} \sum_{t=1}^T y_t^{in} y_t^{out}. 
\end{align}
The inequality constraint for the battery state of charge is modelled as a soft constraint, avoiding the introduction of additional slack variables that would blow up the qubit count and could impair the optimization~\cite{hess_2024}:
\begin{align}
    H_{SoC} = \lambda_{SoC} \sum_{t=1}^T \left(SoC(t) - B_{min} \right)^2 + \left(SoC(t) - B_{max} \right)^2.
\end{align}
Overall energy conservation needs to hold at every time step:
\begin{align}
    H_{E} = \lambda_{E} \sum_{t=1}^T \left(PV(t) + g_t^{in} + b_t^{dis} - L(t) - g_t^{out} - b_t^{ch}\right)^2.
\end{align}
The objective is to minimize the overall monetary cost, which is composed of the cost for net energy import from the grid at a time-dependent price $c_t$, the reward for uncontracted resiliency defined in \ref{eq:res} and a cost for using the battery, since every charge and discharge event reduces the lifetime of the battery.
\begin{align}
    H_{obj} = c_{\text{res}} + \sum_{t=1}^T c_t\left(g_t^{in} - g_t^{out}\right) + \alpha_{bat}\left(b_t^{ch} + b_t^{dis}\right),
\end{align}
where $\alpha_{bat} \geq 0$ is the cost for every unit of energy that flows through the battery. The QUBO model is then given by the sum over all terms: $H=H_{obj} + H_{ch} + H_{gr} + H_{SoC} + H_{E}$.

\section{Algorithms}
\subsection{QAOA and TAE}\label{subsec:qaoa}
QAOA is a variational hybrid quantum algorithm for NISQ hardware developed in 2014~\cite{Fahri_2014}.
QAOA along with many variants has shown promising results on small-scale 
quantum devices for several optimization problems~\cite{Shaydulin_2019}. 
QAOA produces approximate solutions for combinatorial optimization
problems, which are described by a problem Hamiltonian \(H_P\). 
The algorithm consists of $l$ layers of parametrized unitary
operators \(U(\beta, \gamma)\). First, the quantum register is 
initialised in a well-defined state and after applying the unitary
operators the expectation value of \(H_P\) is measured in the final state.
The parameters $\beta=[\beta_1, .., \beta_l],\gamma=[\gamma_1, .., \gamma_l]$ of the quantum circuit are
optimized by classical methods such that the expectation
value of \(H_P\) is minimized. 
Each layer consists of two different kinds of unitaries, \(U(\beta_i)
= e^{i\beta_i H_B}\) and \(U(\gamma_i) = e^{i\gamma_i H_P}\). The mixing unitary \(U(\beta_i)\) typically consists of a series of X-rotations \(R_X(\beta_i)\) applied to each qubit.
This is followed by a combination of single qubit \(Z-\)rotations
\(R_Z(\gamma_i)\) and two-qubit rotation gates \(R_{ZZ}(\gamma_i)\)
composing the \(U(\gamma_i) = e^{i\gamma_i H_P}\) unitary. Multiple
layers of this process correspond to a discretised time evolution
governed by the Hamiltonians \(H_P\) and \(H_B\). As the number of layers \(l \geq 1\),
\(l \in \mathbb{N}\) increases, the quality of the approximation
improves~\cite{Fahri_2014}. The algorithm's
initial state is usually the ground state of \(H_B\), prepared
using Hadamard gates \(H\). To optimize the objective function, the quantum circuit is executed multiple times 
and the qubits are measured in the computational basis.
The expectation value of \(H_P\) is derived by calculating the energy values for all measurement outcomes and minimised by the classical optimizer. The optimal solution is obtained from the state or bit string with the lowest energy value in the
probability distribution retrieved from the final set of parameters.
The algorithm determines the minimum value of the objective function
specified in quadratic unconstrained binary form (QUBO). A classical
algorithm that can efficiently sample the output distribution of
QAOA even for \(l = 1\), cannot exist based on reasonable
complexity-theoretic assumptions. This indicates the possibility
of quantum advantage~\cite{safi2023}.
Along with QAOA, we also test Trotterized Adiabatic Evolution (TAE)~\cite{hess_2024}, that corresponds to executing the QAOA circuit only once with fixed parameters.

\subsection{Classical Solver}\label{subsec:classical_milp}
To obtain a classical reference solution for the QUBO instances,
we solve the same QUBO objective using mixed-integer linear
programming (MILP). This provides a classical benchmark for
evaluating the solutions retrieved from the quantum hardware and,
when solved to optimality, provides the exact
minimum QUBO energy.
Let the QUBO objective be written in matrix form as
\begin{align}
    \min_{\mathbf{x} \in \{0,1\}^{n}}
    E(\mathbf{x})
    =
    \mathbf{x}^{T}Q\mathbf{x}
    +
    c_{\mathrm{off}},
    \label{eq:classical_qubo}
\end{align}
where $Q \in \mathbb{R}^{n \times n}$ is the QUBO matrix,
$\mathbf{x}$ is the vector containing all binary decision variables,
and $c_{\mathrm{off}}$ denotes the constant offset of the QUBO.

For the implementation, the QUBO matrix is first symmetrised. Using a symmetric
matrix, Eq.~\eqref{eq:classical_qubo} can be expanded as
\begin{align}
    \mathbf{x}^{T}Q\mathbf{x}
    =
    \sum_{i=1}^{n} Q_{ii}x_i
    +
    \sum_{i<j} 2Q_{ij}x_i x_j,
    \label{eq:qubo_expansion}
\end{align}
where we use $x_i^2=x_i$ since $x_i$ is binary.

The diagonal terms in Eq.~\eqref{eq:qubo_expansion} are already linear.
However, the pairwise products $x_i x_j$ are quadratic and therefore have to be
linearised before the problem can be passed to a MILP solver. For every
nonzero quadratic interaction, we introduce an auxiliary variable $z_{ij} = x_i x_j$.
For binary variables $x_i$ and $x_j$, this product can be represented exactly
using the linear constraints
\begin{align}\label{eq:binary_product_linearization}
    z_{ij} &\leq x_i, \quad z_{ij} \leq x_j, \\ \nonumber
    z_{ij} &\geq x_i+x_j-1, \quad 0 \leq z_{ij} \leq 1. 
\end{align}
These constraints enforce $z_{ij}=1$ if and only if
$x_i=x_j=1$. Otherwise, $z_{ij}=0$. This is a standard exact
linearisation for products of binary variables.
The equivalent MILP objective is therefore
\begin{align}
    \min_{\mathbf{x},\mathbf{z}}
    \quad
    \sum_{i=1}^{n} Q_{ii}x_i
    +
    \sum_{i<j} 2Q_{ij}z_{ij}
    +
    c_{\mathrm{off}},
    \label{eq:qubo_milp_objective}
\end{align}
subject to the linearisation constraints in \ref{eq:binary_product_linearization} and $x_i \in \{0,1\}$.

Only nonzero off-diagonal QUBO interactions require auxiliary variables.
Consequently, for a QUBO with $n$ binary variables and $m$ nonzero pairwise
interactions, the MILP contains $n$ original binary variables and $m$
additional continuous variables $z_{ij}$.
The resulting formulation is solved using
\texttt{scipy.optimize.milp}~\cite{virtanen2020scipy, scipy_milp}. 
procedure used in our implementation.

The returned bitstring has the same variable ordering as the bitstring used in
the quantum optimization workflow.
An alternative would be to formulate the original microgrid scheduling problem
directly as a MILP. Although such a native MILP is natural for classical
optimization, its operational constraints would normally be represented as
hard linear constraints. In contrast, the QUBO represents these constraints by
finite penalty terms and can therefore assign a finite objective value to
solutions with constraint violations. For this reason, the QUBO-to-MILP formulation
is used here as the primary classical benchmark, ensuring a direct comparison
between the classical and quantum optimization methods.

\section{Experimental Setup}
\subsection{Devices used}

The quantum optimization is executed on a local laptop and on three different devices available on AWS Braket~\cite{aws_braket}: A noiseless statevector simulator (SV1), the Cepheus-1-108Q quantum computer from Rigetti and the Emerald quantum computer from IQM. Both quantum computers are universal gate-model devices based on superconducting qubits. The Emerald device has 54 qubits arranged in a square lattice and interconnected via tunable couplers. The Cepheus-1-108Q system is a 108-qubit device that uses a 3x4 array of twelve interconnected 9-qubit chiplets, each containing a square grid of qubits with tunable couplers and inter-module couplers (IMCs) between the chiplets~\cite{aws_braket}.

The AWS-devices are accessed in an on-demand setting where the costs are proportional to the number of shots and the number of tasks executed. The Rigetti processor called via AWS has a maximum limit of 20,000 gates per circuit. Because of that, we are unable to run problem instances with 48 or 96 qubits on Rigetti, although these would have fit regarding the qubit count. Compiling the QAOA circuits for those problems to the Rigetti native gate set and coupling map given on AWS leads to gate counts higher than 20,000 for 96 qubits already with $l=1$ and for 48 qubits with $l>3$.

\subsection{Input data preparation}

We consider exemplary time series of PV generation and load for a single day in one month of the year. Given the data for a whole year, we average the time series for all days in each month, yielding 12 data sets corresponding to a single day each. The model for a set with $T$ time steps requires $4T$ variables or qubits. To execute the optimization on quantum devices and the noiseless simulator, the number of variables is reduced further by averaging the time series for one day over multiple hours. We create reduced versions of each of the 12 data sets with 4, 6, and 12 time-steps and thus 16, 24 and 48 variables, respectively. 
While a problem with 48 qubits could in principle be run on the IQM machine, we limit the experiments in this work to instances with maximal 24 qubits: already for this problem size the results from quantum hardware are not sufficient and performance is expected to decrease further for larger problems, since the circuit will become even more complex. The runs on the quantum hardware and the SV1 simulator are done with the 24-qubit instance for month April. Noiseless simulation of the quantum optimization for 24 qubits already exceeds the capacities of a standard laptop, which is why the SV1 simulator is used. 

\section{Results}
\subsection{Initial parameters for QAOA}

To improve and speed up the classical parameter optimization in QAOA, meaningful values for the initial parameters can be used. QAOA effectively describes a discretized version of the adiabatic evolution from the ground state of the mixer Hamiltonian to the ground state of the problem Hamiltonian. Therefore, the values $\gamma_i$ are expected to increase with $i$, whereas $\beta_i$ should decrease, ramping up $H_P$ and ramping down $H_B$. With increasing number of layers, this approximation becomes more accurate. We compare initial parameters derived from a linear increase with constant step size, similar as described in~\cite{hess_2024}, with predefined values taken from prior optimization of QAOA. For this purpose, we run a local noiseless simulation of QAOA with $l=[1,...,5]$ layers for 4 different problem instances with 16 qubits. These instances correspond to time series for average days in January, April, July and October, thus averaging over a variation of season-dependent load and PV-profiles. For this simulation, the adam optimizer is used, since it yields the most reliable convergence (see next section) and the number of function evaluations is not relevant here. We average the resulting optimal angles over the 4 problem instances and use these as starting values for optimizing the larger problem instance. 

There has been prior work on how to choose useful initial angles for QAOA, such as deriving initial parameters for $l+1$ layers from the parameters for $l$ layers~\cite{Zhou_2020}. This approach would still require optimizing at least QAOA with $l=1$ also for large problem instances. In practise, the QAOA circuits for large instances (with more than $\sim 40$ qubits) can not be simulated classically any more, as the size of the state space grows exponentially in the number of qubits. These circuits must be run on quantum hardware which involves cost and might lead to imperfect results due to noise. Deriving the parameters for large instances from the optimal values of small instances, which can be simulated on a normal laptop, offers the possibility to speed up the execution on quantum hardware without additional costs. For the use case considered here, the structure of the problem instances is similar for different problem sizes, since the small problems arise from averaging over multiple time steps in the large instance. Thus, it seems a reasonable assumption, that the optimal QAOA parameters might not change much when increasing the problem size. 

\begin{figure}[h]
\includegraphics[width=0.48\textwidth]{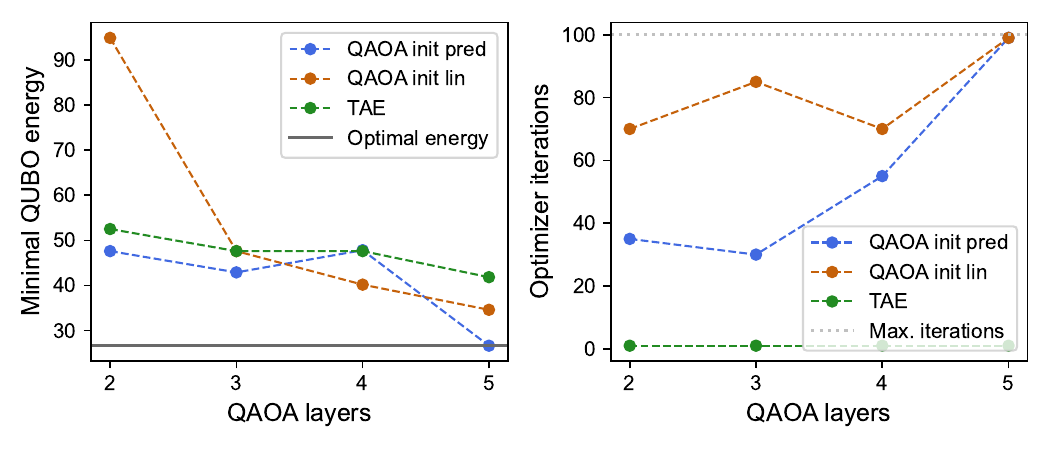}
\caption{Minimal QUBO energy found among all final solution bitstrings and optimizer iterations for QAOA and TAE solving the 6-step instance for month April (24 qubits). The results are obtained from the statevector simulator on AWS. For QAOA, the adam\textunderscore spsa optimizer has been used.}
\label{fig:1_initial_params}
\end{figure}

In Fig.~\ref{fig:1_initial_params}, the influence of the initial parameters on QAOA is investigated for the 24-qubit instance for month April using the statevector simulator from AWS. We consider the minimal QUBO energy found over all bistrings in the final sample and compare it to the known minimum obtained from the classical solver (left panel). In the right panel, the number of optimizer iterations is shown. For $l=5$, the optimization of QAOA did not converge. We also show the results for TAE, so when executing the circuit only once with the given predefined parameters. 
The optimal solution is found only for QAOA with $l=5$ and the predefined initial parameters. In contrast, for the 16 qubit instances used to derive the initial parameters, the optimum is found in all cases with $l>1$. Due to this worse performance of $l=1$ even for noiseless simulation of small instances we decide to skip this layer in the experiments on AWS Braket and start with $l=2$. As expected, the solution quality increases with increasing number of layers, since the approximation of the adiabatic evolution becomes more accurate. For larger problem instances, the circuit is more complex and more layers are needed to find good solutions than for smaller instances. Starting QAOA with the parameters from the small instance improves the solution quality and decreases the number of optimizer iterations used. The performance of TAE is comparable to that of QAOA with predefined parameters, except for $l=5$.  

\subsection{Classical optimizer for QAOA}
The choice of the classical optimizer for QAOA can have major influence on the performance of the algorithm and the ability to execute it on real quantum hardware. 
One important metric to consider when executing circuits on quantum hardware is the number of objective function calls that the optimizer needs per iteration to calculate a parameter update. Each objective function call corresponds to running the QAOA circuit multiple times, defined by the number of shots. Calling the quantum hardware takes a considerable amount of time (see also next section). Moreover, when using quantum computers on-demand, as done in this work, costs increase proportional to the number of shots and calls to the quantum machine. Thus, in order to minimize the overall runtime and cost of the algorithm, a low number of objective function calls per optimizer is desirable. On the other hand, the classical optimizer should converge fast to reduce the overall number of iterations, while delivering meaningful results.  

In noiseless simulations of QAOA, the adam~\cite{Kingma_2017} optimizer has shown good performance~\cite{hess_2024}. As stated in~\cite{pellow_2024}, the noise present in quantum hardware devices impacts the classical optimizer. There, the adam and spsa~\cite{Spall_1992} optimizers are found to perform best under conditions of real noise. Both optimizers are gradient-based methods. The adam optimizer calculates the gradient by varying each parameter separately, requiring $2n$ objective function calls to calculate the gradient for $n$ parameters. On the other hand, the spsa optimizer varies all parameters simultaneously with randomized signs and thus needs only $2$ objective function calls for each gradient calculation, independent of the number of parameters. Especially for higher depth QAOA, this is a major advantage, as the number of optimizer parameters increases linear with the number of QAOA layers.   

We compare the adam and spsa optimizers, as well as our own mixed optimizer, called adam\textunderscore spsa. It uses the same parameter update formulas as the adam optimizer, but approximates the gradient as spsa (for details see~\cite{Kingma_2017} and~\cite{Spall_1992} and the reproduction package), thus also requiring only $2$ function calls per gradient calculation. For all optimizers, the gradients are derived using finite differences. To numerically ease the optimization process, we scale the QUBO energies to lie in the range of 1 when used as objective function. 

\begin{figure}[h]
\includegraphics[width=0.45\textwidth]{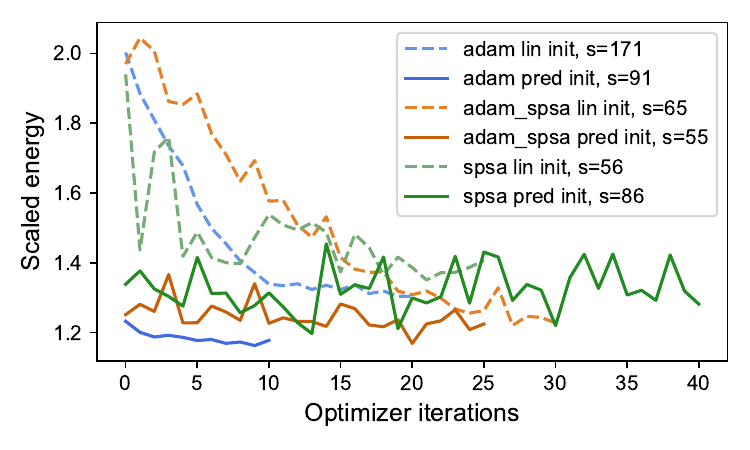}
\caption{Optimizer convergence for the 4-step instance of month April (16 qubits), obtained from noiseless simulation. All optimizers have been tested with two different initial parameter settings. The value $s$ denotes the number of objective function calls. The learning rate for adam and adam\textunderscore spsa is $0.02$, the parameters for the spsa optimizer are $a=0.15$ and $c=0.15$ (see~\cite{Spall_1992, pennylane_spsa})}
\label{fig:2_optimizers}
\end{figure}

Fig.~\ref{fig:2_optimizers} shows the convergence of adam, spsa and adam\textunderscore spsa optimizers in noiseless simulation for a problem instance with 16 qubits and QAOA circuit with $l=2$ layers. The initial parameters are either set with the linear method or the predefined parameters obtained from noiseless simulations are used. 
Overall, the adam\textunderscore spsa turns out to be a good compromise between the fast and reliable convergence of the adam optimizer and the minimal number of objective function calls per gradient from spsa. It shows the least number of objective function calls, converging faster than spsa on average. Using the predefined initial parameters further reduces the number of optimizer iterations for adam and adam\textunderscore spsa in noiseless simulations.

\subsection{Results for 24 qubit instance on hardware}

We solve the 6-step instance for April with 24 qubits using QAOA and TAE on the quantum computers from Rigetti and IQM described in the previous section and compare this to the results from the AWS statevector simulator and the classical baseline. For QAOA, the adam\textunderscore spsa optimizer is used. For both algorithms, the initial parameters are set to the predefined values obtained from the 16 qubit instances. 

\begin{figure}[h]
\includegraphics[width=0.45\textwidth]{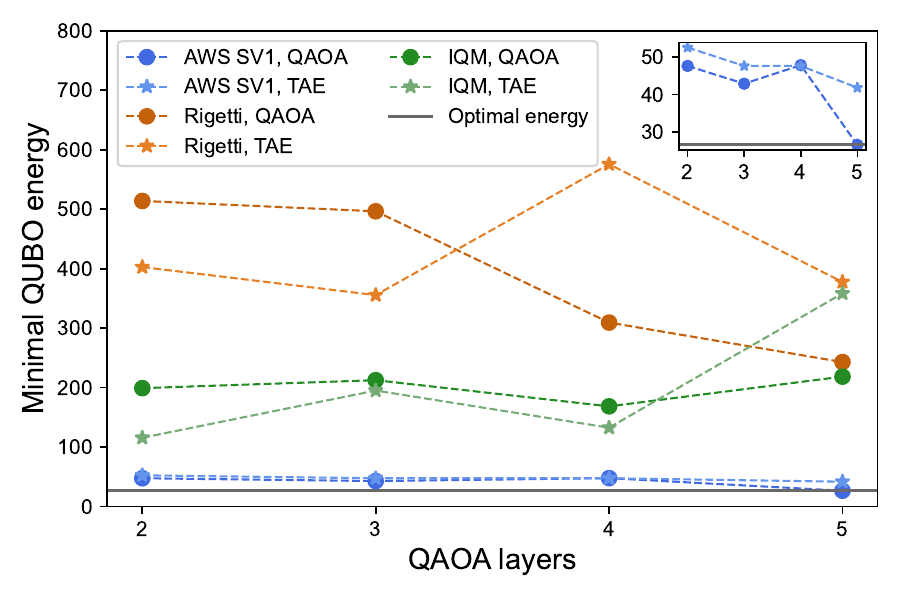}
\caption{Minimal QUBO energies found for the 6-step instance of month April (24 qubits) running the QAOA and TAE algorithms on the SV1 simulator and the quantum hardware devices from Rigetti and IQM. The inset shows a zoom into the data from the simulator.}
\label{fig:3_hardware}
\end{figure}

In Fig.~\ref{fig:3_hardware}, we plot the minimal QUBO energy found in the final sample against the number of QAOA layers. The optimal solution known from the classical solver is only found for QAOA with $l=5$ using the statevector simulator (see also inset of Fig.~\ref{fig:3_hardware}). Note that for the optimal solution, the penalty is not $0$, since energy conservation cannot be fulfilled at every time step due to the discretized transfer steps for battery and grid energy exchange. 
The quantum hardware devices do not find the optimum at all, whereas the IQM machine yields overall better results than Rigetti. This is expected, since the IQM device has higher gate-fidelities, longer coherence times~\cite{aws_braket} and needs less gates due to higher connectivity. Moreover, the classical optimizer converges faster and the runtime for each quantum task on AWS is lower for IQM. The difference in task runtime might be related to classical communication overheads, as measuring the execution time for one objective function call on hardware yields similar times for both devices in the range of 1-2 seconds. However, during the period of our experiments, we encountered quite some internal errors from the IQM device which led to abortion of the calculation: out of 16 trials, 7 failed. Moreover, the queuing time was much longer, up to 4h for IQM and not more than 1h for Rigetti.

In the noiseless simualtion, the performance increases with number of QAOA layers as anticipated. In the presence of noise, the performance is expected to first increase and then decrease when further layers are added, since more and more gates need to be run, each of which adds noise~\cite{safi_2026}. Interestingly, for the Rigetti machine, the results become better with more QAOA layers, reaching similar performance as IQM for $l=5$. A reason for this might be insufficient parameter optimization at lower number of layers: on Rigetti, the optimizer already converges after 25 iterations for $l=2,3$, but takes 60 and 85 iterations for $l=4$ and $l=5$, respectively. So we assume that with 25 iterations on Rigetti, the optimal parameters are not reached and the optmizer is trapped in a local minimum, probably due to the higher noise levels. With optimal parameters, the results from Rigetti might be more comparable to IQM. On the IQM machine, the optimization converges after 25 iterations for all layers. The performance slightly increases and then starts to decrease with $l=5$, showing the expected behaviour on hardware. 
\begin{figure}[h]
\includegraphics[width=0.48\textwidth]{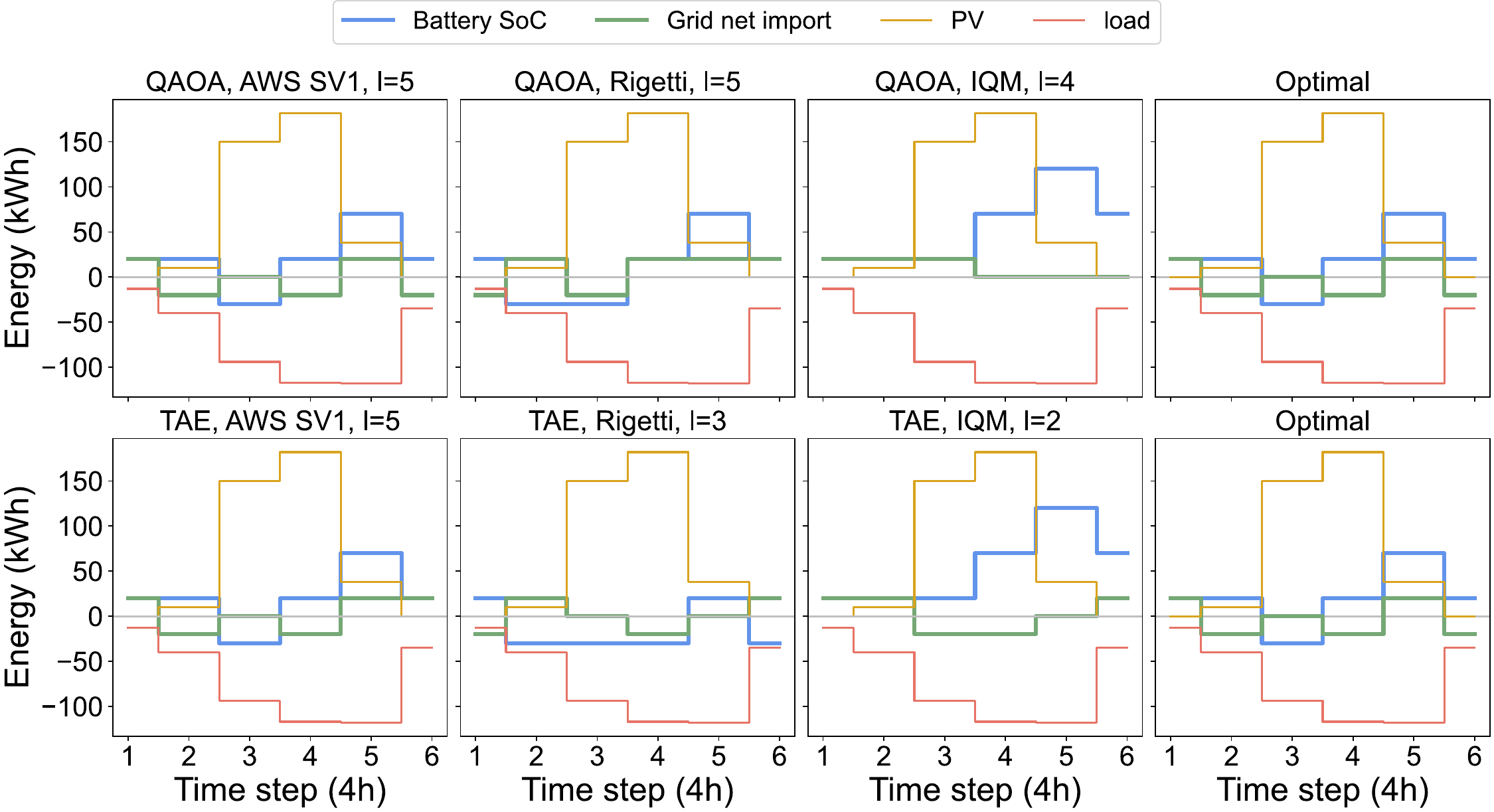}
\caption{Time series of battery SoC and grid transfer derived from best solution found among all QAOA layers for each device and algorithm. The input data for the PV production and load are added for convenience. The last column shows the optimal scheduel obtained using the MILP solver.}
\label{fig:4_schedules}
\end{figure}

The performance of the TAE algorithm is overall comparable to that of QAOA for both hardware devices, finding even slightly better solutions for lower number of layers. While noiseless simulations of the 16 qubit instances have shown that the performance of QAOA is more stable, using TAE with predefined parameters might still be a valid option in cases where getting a good solution is sufficient, taking into account that TAE only needs a single call to the quantum hardware. 

Overall, the solutions currently obtained from the quantum hardware devices are quite far away from the optimum, yielding schedules that might not be useful in practise. The time series for battery operation and grid transfer corresponding to the best solution found over all layers are shown in Fig.~\ref{fig:4_schedules}. An example for a good, though not optimal solution, is the result from TAE on the noiseless simulator, where we just miss the opportunity of selling excess energy to the grid in the last step.

\section{Discussion and Outlook}
In this work we have investigated the use of two different current gate-based quantum computers for solving a site energy dispatch optimization problem with QAOA and TAE, introducing a new strategy for inital parameter setting and and a custom classical optimizer. Within the framework of our tests, the device from IQM performs much better than the Rigetti machine leading to better results while using less and faster optimizer iterations. The Rigetti quantum computer has more qubits, but larger problem instances cannot be run due to the high noise levels and restriction on the circuits. The results obtained from both hardware devices are not good enough yet to be used in practise. To employ quantum solutions for energy dispatch optimization in the future, not only the qubit count of the machines but also the gate fidelities need to improve, enabling better parameter optimization, the execution of deeper circuits and tackling larger problem instances. Moreover, the embedding of quantum hardware in classical workflows needs to improve, reducing communication and other computational overheads that entail slow execution of the quantum tasks. 

Initializing the classical optimization in QAOA with the parameters found from smaller problem instances reduces the optimization time and improves the result quality. Thus, this is a promising approach and might be worth testing in future experiments with larger problem instances and other optimization problems. The choice of the mixed adam\textunderscore spsa optimizer for QAOA on noisy devices turns out to be a good compromise between reliable convergence and minimal number of objective function calls. 

The overall performance of the QAOA algorithm clearly decreases when increasing the problem size from 16 to 24 qubits, even in the noiseless simulation with well-suited initial parameters. For larger problems, the QAOA circuit and the resulting energy landscape for the classical optimizer become more complex, increasing the probability of being trapped in local minima. Thus, further development of classical optimizers for QAOA on noisy hardware will be helpful for future experiments. 

With carefully chosen input parameters, the TAE algorithm can be a robust alternative to QAOA on quantum hardware, saving time and costs, especially when obtaining optimal solutions is not of prime importance.  

The presented results should be interpreted with some care, as their generalisability may be limited. We only investigate a single problem instance and perform one experiment run for each setting with a limited number of shots. Since quantum measurements sample from probability distributions, the results are subject to statistical fluctuations. Also, the observed dependence of the QAOA performance depending on the number of layers should be investigated further beyond $l=5$ to draw more general conclusions here.
For research purposes, extensive benchmarking with multiple problem instances of different sizes, a large number of shots and many repetitions of the same setting would be desirable. However, the purpose of this work is to test quantum computing for a realistic application setting with practical limitations on costs and time.

To further improve the performance of QAOA and TAE on quantum hardware and to investigate the influence of different noise levels on optimal parameters, the initial QAOA angles could be estimated from noisy simulations of small problem instances. 
Moreover, other superconducting quantum devices or quantum computers based on other technologies such as ion-traps could be tested. The latter usually have less qubits, but feature higher gate fidelities and all-to-all connectivity. 

In general, quantum computing is still being developed and the qubit count as well as the noise levels and coherence times of the devices need to be improved to make them suitable for solving energy optimization problems as the one considered in this work. In the upcoming years, the quantum hardware is expected to mature, enabling the implementation of quantum error correction and thus execution of fault-tolerant quantum algorithms. But also hybrid variational approaches such as QAOA, which might remain an important building block for quantum optimization in the future, will profit from higher quality machines. 

We would like to thank Ali Bidram for valuable input and discussions.


\bibliographystyle{IEEEtran}
\bibliography{bibcontrol, bibliography}

\end{document}